\documentclass{article}
\usepackage{amsmath, amsthm, amssymb, mathtools, outlines}
\usepackage{tikz, physics, comment, cancel}
\usepackage{array, float} 
\usepackage[colorlinks=true, linkcolor=blue]{hyperref}
\usepackage{graphicx, authblk} 
\usepackage[english]{babel}

\allowdisplaybreaks
\numberwithin{equation}{section}

\newtheorem{theorem}{Theorem}

\title{Against PVM-fundamentalism:\\On the philosophy of generalized measurements}
\author[1]{Matthew B. Weiss}
\author[2]{Gino Elia}
\author[3]{Jacques Pienaar}
\affil[1]{University of Massachusetts Boston: QBism Group}
\affil[2]{Ludwig Maximilian University of Munich}
\affil[3]{Instituto de Fısica, Universidade Federal do Rio de Janeiro}
\date{\today}

\begin{document}

\maketitle

\begin{abstract}
This article examines the claim that POVMs are reducible to projective measurements (PVMs). The classic textbook presentation of quantum mechanics poses two forms of state update: continuous unitary evolution and discontinuous projection conditional on a measurement outcome. The tension between these two famously generates the measurement problem. More modern texts, however, emphasize the role of generalized quantum measurements (POVMs) and quantum instruments, which provide a more flexible state update rule. Two disparate philosophical pictures emerge: whereas PVMs encourage the imagery of wave collapse, POVMs encourage a more information-theoretic point of view. Nevertheless, the Naimark dilation theorem establishes that any POVM can be implemented by a PVM on an extended Hilbert space. For this reason, it is often claimed that POVMs can be reduced to PVMs, which are thought to be more fundamental. Drawing on a wide literature, we deconstruct the folklore surrounding POVMs, e.g., debunking the misconceptions that POVMs require an ancilla for implementation and that they are merely ``blurry'' PVMs. We highlight recent work showing that multiple POVMs cannot be jointly dilated in such a way that preserves their relations of joint measurability. We challenge the claim that PVMs hew closer to classical intuitions about what a measurement should be. If we understand classicality in terms of a phase-space representation, then POVMs are a much more natural choice than PVMs. In total, we invite physicists to examine their assumptions about the nature of quantum measurements, and philosophers of physics to confront POVMs as a legitimate site of conceptual exploration, as they provide a way of bypassing the tension of the measurement problem altogether, suggesting the mysteries of quantum theory are best appreciated elsewhere.
\end{abstract}


\section{Introduction}

In the traditional textbook portrayal, the primary mathematical object of quantum theory is the state vector, continuously rotated under unitary evolution, or else projected conditional on the outcome of a ``sharp'' measurement. To resolve the tension between these two forms of state update, it is common to privilege the former, dilating or enlarging the system under consideration so that state projection is elided in favor of the smooth evolution of an entangled superposition of system and apparatus. A school of thought around quantum mechanics unfolds, sometimes called the ``Church of Larger Hilbert Space" \cite{bennett_talk}. By contrast, modern quantum mechanics emphasizes a more sophisticated tool set: density matrices, positive operator-valued measures (POVMs), and quantum instruments. This is especially true in the now mature fields of quantum information theory and quantum computation. For some, this tool set makes quantum theory appear less of a generalization of classical physics than of classical probability theory, leading to a distaste with the inflationary move of dilation, shepherding the congregation instead to the so-called ``Church of Smaller Hilbert Space,'' which refuses the impulse to ontologize the quantum formalism. But the devotees of the Church of the Larger Hilbert space appear to have a powerful rejoinder on their hands. Naimark's dilation theorem shows that a POVM can always be construed as a projective measurement on an extended Hilbert space---and so, going even further, as just unitary evolution after all. Even if one does not go that far, conventional wisdom often holds that in light of this, any POVM is ``really'' a projective measurement (PVM) in disguise: consequently, despite the practical and conceptual advantages afforded by POVMs, the \textit{worldview} underpinning projective measurements is thought to escape critique.

Our primary goal is to argue that this position is false: POVMs are not reducible to PVMs. Our hope is that removing this obstacle paves the way for more open-ended philosophizing about POVMs, which evade the traditional opposition of unitarity/projection. First, we introduce both projective measurements and POVMs, with the particular aim of showing how different presentations of the same theory exert particular interpretative pulls on the student. Second, we tackle the revenge of projective measurements: the dilation theorems, which seem to suggest that POVMs are reducible to PVMs. Third, we engage in a thorough critique of the prevailing folklore about generalized measurements. We show that generalized measurements can in fact be implemented without ancillas, but that not every POVM can be simulated by PVMs on the same system: genuinely nonprojective POVMs exist. Similarly, we show that not every POVM can be regarded as merely a noisy, fuzzy, or imperfectly performed PVM: essentially, only so-called commutative POVMs have this property. We emphasize that a Naimark dilation does \emph{not} always amount to modeling the coupling of the system to apparatus degrees of freedom: in many cases, the ``ancilla'' is already part of the system of interest, and performing a POVM is as natural as performing a PVM. We show that in fact generalized measurements are ubiquitous in the lab setting, and projective measurements are more difficult to perform and often arise as a limiting case through the use of POVMs. We report a decisive argument that when one considers not just a single POVM but a whole family of them, Naimark dilations cannot preserve their joint measurability structure, a fact highly relevant to understanding contextuality scenarios. Next, we question the idea that without a measurement model, we lack something fundamental: tomographic procedures reveal that what is really at stake is coherence between probability assignments, and measurement models are best understood as additions to one's mesh of beliefs and not reductions of one belief to another. And in fact, we show that there is nothing specifically quantum about Naimark dilations at all. In the final section, we deconstruct the idea that POVMs defy classical intuition due to the overlap of the effects by showing that this is simply relative to one of many ways of cashing out (non)classicality. 

\section{Quantum Measurements}

\subsection{Projective measurements}

In introductory texts, a quantum state is commonly introduced in the form of a \emph{state vector}, e.g.,
\begin{align}
    |\psi\rangle = \alpha |\text{alive}\rangle + \beta|\text{dead}\rangle.
\end{align}
Two classical opposed possibilities, that a poor cat is alive or dead, are \emph{superposed} in some mysterious sense, weighted by $\alpha$ and $\beta$ which, to make things yet worse for the innocent student, are valued in the complex numbers \cite{Schrodinger1935Cat}. The equation seems to say: the cat is neither alive nor dead but seemingly both---or neither? And yet, if you open up the absolutely sealed cage in which the cat is confined, the theory promises: either the cat is dead or the cat is alive. Specifically, upon observation, one should update their quantum state in one of two ways,
\begin{align}
    |\psi_1 \rangle &= \xcancel{\alpha |\text{alive}\rangle} + \beta|\text{dead}\rangle\simeq|\text{dead}\rangle\\
    |\psi_2 \rangle &= \alpha |\text{alive}\rangle + \xcancel{\beta|\text{dead}\rangle}\simeq|\text{alive}\rangle.
\end{align}
In this way, quantum measurement appears to be essentially a matter of \emph{crossing things out}. Once observation has narrowed down some range of possibilities, one ought to cross out those terms in a superposition which are incompatible with observation. We drop the complex coefficients on the right hand sides of the two equations because quantum mechanics deals in probabilities. The famous \emph{Born rule} allows one to calculate probabilities for different observations, and in this context, $P(\text{alive})=|\alpha|^2$ and $P(\text{dead})=|\beta|^2$, where $|\cdot|$ is the magnitude or length of the complex number, understood as an arrow in the plane. This implies the state is normalized, i.e., $|\alpha|^2 + |\beta|^2=1$. The way we have rigged the game, it should be obvious that once state of the cat is confirmed (e.g., alive) the coefficient out front ought to be 1.

A compelling Copenhagen-style narrative is already developing. Quantum mechanics is about how classically contradictory properties may be superposed in a kind of ontological limbo. When we make a measurement, we find out what property is in fact actualized, and then cross out all the terms in the superposition which refer to properties incompatible with observation. The theory does not pick out exactly which properties will be actualized, but we are compensated with probabilities. Crucially, if we repeat a measurement, we expect to get the same result, since we have already crossed out incompatible terms. We are thus reassured that a stable property has manifested from the superposition. We can formalize the notion of ``crossing terms out'' by introducing for each possible observation a \emph{projector} $\Pi$, a mathematical object which crosses out incompatible terms when it acts on the state vector $|\psi\rangle$. In the example above, $\Pi_{\text{dead}}|\psi\rangle = \beta |\text{dead}\rangle$, and using some linear algebra, the Born rule may be reexpressed as $P(\text{dead})=\langle \psi|\Pi_{\text{dead}}|\psi\rangle = \tr(\Pi_{\text{dead}}|\psi\rangle\langle \psi|)$. The measurement itself may be represented by a set of projectors $\{\Pi_i\}$ which project onto \emph{mutually orthogonal subspaces} of the Hilbert space in which the quantum state lives. Our intuition that each outcome is perfectly distinguishable is captured by the orthogonality of the projectors, which implies that repeated measurements ought to give identical answers.

Most of the measurements traditionally considered in introductory texts and popular books, e.g., measurements of position, momentum, energy, angular momentum, and so forth, are of this type: projective measurements. In fact, such references tend to only emphasize projective measurements in their treatments of quantum measurement \cite{barad2007, brukner2015, griffiths2005, Jammer1974, sakurai2017}, and the same goes for philosophers of physics \cite{Albert1992, Maudlin2019, Putnam1979}. Projective measurements were traditionally formulated in terms of \emph{self-adjoint operators} on a Hilbert space: quantities like position or momentum which were represented classically by mere numbers were ``quantized'' into such operators. A self-adjoint operator is guaranteed to have a \emph{spectral decomposition},
\begin{align}
    A = \sum_i \lambda_i \Pi_i,
\end{align}
where the $\{\lambda_i\}$ are real-valued eigenvalues and the $\{\Pi_i\}$ are projectors onto the corresponding eigenspaces.\footnote{For concreteness, taking the Hilbert space to be a finite dimensional vector space over the complex numbers, we can represent such an operator as a $d \times d$ dimensional matrix satisfying $A=A^\dagger$, where $A^\dagger$ is $A$ complex conjugated and transposed.} The eigenvalues are interpreted as the outcomes of the corresponding measurement. For instance, the possible values of the energy are the eigenvalues of the energy operator, the possible values of the angular momentum along some axis are the eigenvalues of the corresponding operator, and so on. The self-adjointness of $A$ guarantees that the projectors $\{\Pi_i\}$ project onto mutually orthogonal subspaces and sum to the projector onto the entire space, that is, the identity matrix. This is the simplest definition of a projective measurement,
\begin{align}
\label{PVM}
(a) \  \Pi_i=\Pi_i^\dagger, && (b) \ \Pi_i^2 = \Pi_i, &&  (c)\ \sum_i \Pi_i = I.
\end{align}
More formally a \emph{projective valued measure} is defined in terms of a sample space $\Omega$ and a $\sigma$-algebra $\Sigma$ on $\Omega$ \cite{Hall2013QuantumTheory}. A PVM is a map from $\Pi:\Sigma \rightarrow \mathcal{B}(\mathcal{H})$, the set of bounded self-adjoint operators on a Hilbert space such that $\forall \sigma \in \Sigma$, $\Pi(\sigma)$ is an orthogonal projection. The empty set $\{\}$ and $\Omega$ itself must be mapped to 0 and $I$ respectively, and the union of disjoint sets in $\Sigma$ must be mapped to the corresponding sums of projection operators and the intersection of sets must be mapped to the product of projectors. One can check that the simple discrete PVMs we defined above satisfy these properties: the usefulness of the more general definition lies in its ability to handle measurements with a continuum of outcomes and on infinite dimensional Hilbert spaces, niceties which need to concern us here. Crucially, however, the set $\Omega$ here is meant to represent the atomic outcomes \emph{of the observable}, e.g., positions on a line. $\Omega$ does \emph{not} coordinate the space of all possible measurements, as does a sample space in classical probability theory.

Upon obtaining an outcome of a projective measurement, the post-measurement state is given by the application of the corresponding projector onto the state: sometimes this is called the eigevector-eigenvalue link \footnote{The eigenvector-eigenvalue link is philosophically contentious for opposed reasons. One objection is that it gives one the impression that only the outcomes tied to observables count as physical. Another objection, opposite in spirit to the first, is that it gives one the impression that the system ``really" has a specific state after measurement. Suffice to say, the link leaves a bad taste for mutually contradictory reasons.}. The idempotent property $\Pi^2 = \Pi$ is related to the repeatability of a measurement: applying the projector knocks the state into one of the subspaces defined by the measurement, and so applying twice makes no difference. In fact, the three conditions in Eq. \!\ref{PVM} imply orthogonality, or $\Pi_i\Pi_j = 0$ if $i\neq j$: so each projector projects onto a disjoint subspace. In this way, a projective measurement partitions a vector space into mutually orthogonal subspaces. This is analogous to the way that a sharp measurement in classical probability partitions the sample space of atomic events into mutually disjoint subsets whose union is the entire sample space. 

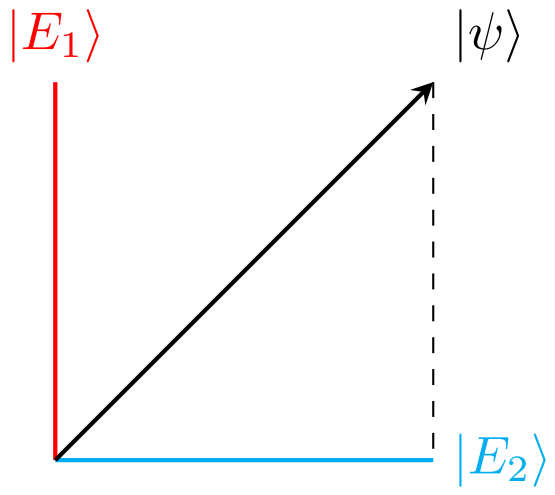
\begin{figure}[H]
\centering
\begin{tikzpicture}[>=stealth]
  \draw[red, thick] (0,0) -- (0,2.5) node[above] {\textcolor{red}{$|E_1\rangle$}};
  \draw[cyan, thick] (0,0) -- (2.5,0) node[right] {\textcolor{cyan}{$|E_2\rangle$}};
  \draw[thick,->] (0,0) -- (2.5,2.5) node[above right] {$|\psi\rangle$};
  \draw[dashed, black] (2.5,2.5) -- (2.5,0) node[anchor=east]{};
\end{tikzpicture}
\caption{Schematically, the projection of a state vector $|\psi\rangle$ onto the one-dimensional subspace $|E_2\rangle$: the so-called \emph{collapse of the wavefunction}.}
\end{figure} 

Let us say a little more about such classical probabilistic models. In such a scheme, different measurements correspond to different partitions of an underlying sample space. In this context, we may identify the atomic events in such a sample space with conjunctions of properties of a physical system. The most fine grained possible measurement reveals which of these fundamental properties obtains, while other measurements may be understood as coarse-grainings of this maximally fine-grained measurement. For instance, the probability for outcome $A$ of one measurement \emph{and} outcome $B$ of another measurement to occur is given by summing the probabilities assigned to the atomic events in the set intersection of the sets corresponding to $A$ and $B$. In short, in such a model, all measurements are coordinated by a simple sample space. In quantum mechanics, the situation is quite different: instead of a single coordinate sample space, we have a vector space whose partitions correspond to projective measurements. If one wishes to maintain the notion of a system's ``having a property'' one may, following von Neumann and others, identify ``having a property $a$'' with the state vector $|\psi\rangle$ lying in a particular subspace $A$ with projector $\Pi_A$ since this implies certainty for the outcome of the corresponding projective measurement.

Indeed, projective measurements give birth to the idea of superposition itself. Each such measurement corresponds to an orthonormal basis, or roughly, a coordinate system, in which to represent a state vector $|\psi\rangle$, which is itself basis independent. Calculating probabilities becomes a matter switching coordinate systems. For example, suppose we consider the energy operator $H$, and for simplicity, assume its eigenspaces are all one-dimensional. Thus we can write
\begin{align}
    H = \sum_{i=1}^d E_i |E_i\rangle\langle E_i|,
\end{align}
where $E_i$ are the possible values of the energy. Using the resolution of the identity, we have for any vector in the Hilbert space $|\psi\rangle$, 
\begin{align}
    |\psi\rangle = \left[\sum_i |E_i\rangle\langle E_i|\right]|\psi\rangle = \sum_i e_i |E_i\rangle,
\end{align}
where $e_i = \langle E_i|\psi\rangle$. In this way, an observable allows us to write any state vector as a linear combination, or \emph{superposition}, of its eigenstates. As long as the state vector is normalized ($\langle \psi|\psi\rangle =1$), the probability of obtaining energy value $E_i$ is $e_i e_i^*=|e_i|^2$. Afterwards, we ought to cross out any incompatible terms in the superposition, leaving $|E_i\rangle$ (e.g., ``I see the cat is alive and kicking"). If we repeat the measurement in the same basis, idempotence tells us we ought to obtain the same outcome $e_i$ with certainty, supporting the impression that property has been determined. But if we measure a different observable, with a different resolution of the identity, such that $|E_i\rangle = \sum_i f_i |F_i\rangle$, then we can expect to get outcome $F_i$ with probability $|f_i|^2$.

At best then, an ``observable'' encodes a set of values for a specific measurement or a \textit{question posed} to a quantum system, although not a ``preexisting" value as was the case for classical theory. One could say a property only becomes so in the context of the observable that defines a possible measurement of that system. If one asks a different question, e.g., about the system having property $b$, the answer need not be determined, nor indeed, if after measuring $b$, one subsequently asks after property $a$ again.\footnote{It is worth mentioning that non-commutativity alone does not force any definite conclusion about the nature of hidden variables. It is common to distinguish the idea that a measurement outcome is basis-dependent from hidden variables ($\lambda's$). The term ``property" or ``fact" usually refers to an outcome, but in psi-epistemic models it denotes an ontic state.} For example, in a Stern-Gerlach experiment, performing a measurement along the $Z$-axis and then measuring along the $X$-axis scrambles the probabilities: this is represented by the failure of the self-adjoint operators corresponding to these measurements to commute. Thus if one wants to keep the language of \textit{properties} for observables, one must either recognize a state is a collection of mutually incompatible properties or restrict our epistemic access to them for a given experiment.\footnote{The latter conclusion is essentially the same as the EPR experiment \cite{EPR1935} One could deduce the position and momentum of the second particle, despite those observables belonging to exclusive measurement contexts. The ontological models framework generally introduces hidden $\lambda$'s beneath measurement outcomes.} An observable is trying to do two jobs conceptually, on the one hand, as a kind of measurement we can perform, and on the other hand as signifying a property inherent to a system. The dependency of the post-measurement state on the chosen basis is, in fact, a strong reason to dissociate observables from the notion of properties.

In general, the recording of an outcome need not automatically prescribe how to update the state: it does not tell one what state a system has or even if there is one. The use of projectors makes the eigenvalue-eigenvector link seem natural, inevitable even, as if there was only \textit{one} story of state-updating. The intuition this also builds is that the specific \textit{instrument} is baked into the measurement process, as if the story of how the apparatus disturbs the system specifies how the state changes. This is a consequence of tying state-updating to measurement outcomes. As we will see with POVMs in section 4.5, the choice of instrument or measurement model is actually an addition to the measurement process. 

Finally, we ask: where does a state vector $|\psi\rangle$ come from? One way is to begin with a classical Hamiltonian, specifying the energy of the system as a function of e.g., positions and momenta, quantize them, and find the eigenvectors of the now quantized Hamiltonian. But in fact, $|\psi\rangle$ can be constructed entirely from probabilities. Crucially, however, this cannot be done with the probabilities for a single projective measurement. For instance, if $|\psi\rangle = \alpha |0\rangle + \beta |1\rangle$, then from a projective measurement $\{|0\rangle\langle 0|, |1\rangle\langle 1|\}$ on many copies of the system, one can come to reliable assignments of $P(0)=|\alpha|^2$ and $P(1)=|\beta|^2$. But clearly, this cannot determine $\alpha$ and $\beta$ themselves. For example, such a measurement cannot distinguish between $\ket{\psi} = \frac{1}{\sqrt{2}}(\ket{0} + \ket{1})$ and $\ket{\psi} = \frac{1}{\sqrt{2}}(\ket{0} - \ket{1})$: it assigns probability $1/2$ to both states. Indeed, a single PVM is not \emph{informationally} or \emph{tomographically} complete. But one can develop a set of PVMs for which an assignment of expectation values is equivalent to assigning a quantum state \cite{Prugovecki1977InformationalCompleteness, Busch1991InformationalCompleteness}. For a qubit, for instance, no less than three PVMs are required to determine the quantum state (for example, for a spin, measurements along the $X$, $Y$, and $Z$ bases). We return to the idea of informational completeness: for now we note that this supports the idea of the quantum state as, in Schr\"odinger's words, a ``catalogue of expectations'' \cite{Schrodinger1935Cat}.

\subsection{Generalized measurements}

We began our discussion of projective measurements by putting the spotlight on the state vector $|\psi\rangle$: in fact, we saw how state vectors and projective measurements are intertwined, projective measurements furnishing bases in which we might expand $|\psi\rangle$, giving meaning to superposition itself. As we saw, the formalism makes measurement appear to be a matter entirely of ``crossing things out'' in a superposition. But now let us begin from a different point of view. The more general notion of a quantum state is a \emph{density matrix} $\rho$. Every state vector $|\psi\rangle$ corresponds to a density matrix, $|\psi\rangle\langle \psi|$, which is in fact the projector onto $|\psi\rangle$: these are called pure states. But we also admit arbitrary statistical mixtures of pure states, called mixed states: $\rho = \sum_i P(\psi_i) |\psi_i\rangle\langle \psi_i|$ for any set of pure states $\{|\psi_i\rangle\}$ and probabilities $\{P(\psi_i)\}$ summing to 1, corresponding e.g., to a situation where we would like to assign a pure state, but we are uncertain about which one. We will see that density matrices can also arise by marginalizing over part of an entangled quantum state (a so-called ``reduced" density matrix). More abstractly, a density matrix is any $\rho$ which is positive semidefinite, $\rho \ge 0$, and which satisfies $\tr(\rho)=1$: these guarantee that any computed probabilities lie in $[0,1]$. Whereas the state vector $|\psi\rangle$ puts the spotlight on superposition, the density matrix $\rho$ puts the spotlight on the \emph{convex geometry} of the space of states. For instance, for the simplest quantum system, a qubit, the state-space forms the surface and interior of a 2-sphere in three dimensions. The pure states live on the surface, while the mixed states live in the interior. 

Earlier when we wrote the Born rule as $P(\text{dead})=\tr(\Pi_{\text{dead}}|\psi\rangle\langle \psi|)$, we were already using precisely the form appropriate for density matrices\footnote{Substituting in a decomposition for $\rho$,
\begin{align}
    P(\text{dead})=\tr(\Pi_{\text{dead}}\rho) =  \sum_i P(\psi_i)\tr(\Pi_{\text{dead}}|\psi_i\rangle\langle \psi_i|) = \sum_i P(\text{dead}|\psi_i)P(\psi_i),
\end{align}
exactly as one would desire for a statistical mixture of pure states.}: $P(\text{dead})=\tr(\Pi_{\text{dead}}\rho)$. We can now ask: \emph{what is the most general form of the Born rule, that is, what is the most general rule of the form $P(E_i)=\tr(E_i\rho)$, which gives valid probabilities}? The answer yields quite naturally the idea of a generalized quantum measurement. For it turns out the positive semidefinite operators $E \geq 0$ are the largest possible set of operators $E$, such that $\forall \rho: \tr(E \rho)\ge 0$.\footnote{This follows from the self-duality of the positive semidefinite cone \cite{FarautKoranyi1994}. In \cite{fritz2026measurementseffects}, Fritz makes exactly this point, that if one begins with the space of density matrices, then considering the set of all mathematical possible effects yields the set of POVMs. Anticipating our later arguments, he writes ``introductory quantum mechanics typically only introduces \emph{projective} measurements,'' but, he argues, this corresponds to an appreciably different version of quantum theory: ``the choice between POVM and projective measurements leads to distinct quantum theories that should arguably be carefully distinguished, since they are physically and empirically inequivalent.'' The point is that is if one considers a model in which a quantum system is assigned a larger Hilbert space than its environment, then it is simply not true that every POVM can be dilated to a projective measurement.}. Therefore if we consider a set of operators $\{E_i\}$ satisfying
\begin{align}
    (a) \ E_i = E_i^\dagger && (b) \ E_i \ge 0, && (c) \ \sum_i E_i = I,
\end{align}
then for any density operator, $P(E_i)=\tr(E_i \rho)$ will be a valid probability distribution, as natural a definition of a measurement as any. The above three properties are the definition of a generalized quantum measurement, at least for a finite set of outcomes. More formally, let $\Omega$ be a set of atomic measurement outcomes, and $\Sigma$ a $\sigma$-algebra over $\Omega$. Then a positive operator-valued measure (POVM) is a map $\Sigma \rightarrow \mathcal{B}(\mathcal{H})$ such that for $\sigma \in \Sigma$, $E(\sigma)$ is a positive semidefinite operator; this map ought to satisfy countable additivity, so that the union of pairwise disjoint sets $\cup_i \sigma_i$ maps to the sum $\sum_i E(\sigma_i)$, and finally $E(\Omega)=I$. Indeed, when $\Omega$ is a finite set, this coincides with our earlier characterization. The elements of a POVM $\{E_i\}$ are often called ``effects." The point is that unlike a PVM, the effects of a POVM need not be projectors, and in fact may have nonzero overlap: $\tr(E_i E_j) \neq 0$ for $i\neq j$. We can also see, however, that the POVM concept subsumes PVMs under its umbrella.

But unlike a PVM, a POVM does not prescribe a transformation of the state. For this, we need a further notion, that of a \emph{instrument}, and different instruments may correspond to the same POVM \cite{DaviesLewis1970}. In contrast, a PVM has only one trick: projection onto a subspace, whereas the effects of a POVM, in some sense, model the informational response of a system, rather than inquiries into a system's properties. An instrument is given by a set of so-called Kraus operators $\{K_i\}$, which satisfy $\sum_i K_i^\dagger K_i = I$. The operators $E_i = K_i^\dagger K_i$ are the corresponding POVM elements: these will be Hermitian and positive semidefinite, as required. In fact, there is unitary freedom in the choice of Kraus operators since $E_i = K_i'^\dagger K_i' = K_i^\dagger U_i^\dagger U_i K_i = K_i^\dagger K_i$, where $U^\dagger U = I$. After obtaining outcome $E_i$, we update the state according to
\begin{align}
    \rho_i = \frac{K_i \rho K_i^\dagger}{P(E_i)}.
\end{align}
One must choose a specific instrument for the POVM to specify a post-measurement state, where a canonical choice is $K_i = \sqrt{E_i}$. A POVM is a well-defined measurement before the choice of instrument: one already has a probability distribution over a set of outcomes. In this way, POVMs prompt a shift in perspective. A projector in a PVM appears to ask the question: ``Does the system have this property?'' After observing the outcome, we project the state into the eigenspace associated with that property. The matrimony of measurement and of instrument is ordained by the eigenvalue-eigenvector link. What conceptual picture of measurement do POVMs provide? An appropriate visual for a POVM is a possible intervention on a system---a set of outcomes $\{E_i\}$ with probabilities $P(E_i)$---but the concept of measurement precedes the implementation. The material relevance of the instrument concerns what future state one ought to assign to a system after a POVM has been performed, which may yet be a dramatic change, or far more gentle than a projection could ever be.

For those readers less familiar with POVMs we provide here a brief review of their history and central importance in quantum theory today. As recounted in \cite{Ali2009}, the formal idea of a generalized observable has several origins. G\"unter Ludwig and the Marburg school in the 60's and 70's developed an axiomatization of the measurement process through which it became possible to discuss the \emph{joint measurement} of orthodox observables like position and momentum, something seemingly impossible in the standard formalism \cite{Lud64, Lud70} \footnote{For those worried about the uncertainty relations, recall that the principle provides a bound on the measurement resolution of certain pairs of observables. It does not simply say that two observables cannot be measured at the same time. Nothing precludes giving up the some of the sharpness of one observable to measure both.}. The catch, of course, is that such measurements cannot be \emph{sharp} \cite{BLH07}. The Marburg school developed the use of convex cones and ordered vector spaces in the analysis of statistical theories, which led to the development of what are nowadays called \emph{generalized probabilistic theories}. On the other hand, in the 1950's the notion of conditional expectation in classical probability was formulated algebraically \cite{Moy54, NT54} and consequently extended to the nonclassical setting \cite{NU62, Ume54}. In this line, Davies and Lewis, in their work on measurement theory and quantum stochastic processes, defined conditional expectations as dual to measurements \cite{DaviesLewis1970, Dav70, Dav76}. Davies and Lewis argued that the repeatability of PVMs were too restrictive \cite{DaviesLewis1970}. Holevo took the further step of characterizing POVMs as full generalizations of quantum measurements, those with nonorthogonal resolutions of the identity \cite{Holevo1973}. Even in the 1960's, Jauch and Piron were already using POVM to generalize the notion of localizability \cite{JauchPiron1967}. Some further history is encapsulated in \cite{Brandt1999}. POVMs also arose independently in the emerging field of quantum information, particular in the work of Holevo and Helstrom \cite{Hel76, Hol82}.

With the maturity of quantum information theory, POVMs have become ubiquitous in quantum applications.\footnote{POVMs are commonplace in modern quantum textbooks \cite{NielsenChuang2010}. They form an essential part of the analysis of quantum state discrimination and optimal signal detection \cite{Holevo1973,BarnettCroke2009}; quantum state and detector tomography \cite{DAriano2003,Scott2006,Lundeen2009}; quantum parameter estimation and metrology \cite{BraunsteinCaves1994}; quantum communication and cryptography \cite{Scarani2009,Renes2004}; and measurement-based quantum computation \cite{Biggerstaff2009}. POVMs provide a natural language for continuous quantum monitoring, feedback control, and measurement-based error correction \cite{JacobsSteck2006,Ahn2002}.} POVMs are also essential to quantum foundations. Their joint measurability properties play a central role in the study of Bell nonlocality and quantum steering \cite{Wolf2009,Uola2014}. The space of POVMs itself has been investigated, for example in \cite{Haapasalo2011, Sents2013}. Spekkens introduced the notion of \emph{generalized contextuality}, and he gives an example of contextuality for a qubit, which can only be witnessed once POVMs are allowed  \cite{Spekkens2005}. POVMs allow for a generalization of Gleason's theorem, which gives a fundamental result about the Born Rule. The theorem shows that for Hilbert space dimension $d>2$, the only consistent way of assigning probabilities to projectors $\Pi$ is by taking $\tr(\Pi \rho)$ with some density operator $\rho$, i.e., the Born Rule \cite{Gleason1957}: Busch has given a proof for any dimension by working with POVMs instead of PVMs \cite{Busch2003, Caves2004}.\footnote{Bush et al's texts develop quantum mechanics from a POVM-first point of view \cite{busch1995, busch2016}. \cite{busch1996} surveys the pre-POVM ``standard model'' of quantum measurement; this can be compared to the account in \cite{Neumaier2025}. Busch and later Jaeger developed a notion of \emph{unsharp properties} based on taking POVMs as the fundamental observables, and interpreting them in terms of an ontological notion of potentiality \cite{busch1986, busch2010}.}

Finally, we return to the notion of \emph{informational completeness}. We saw earlier that no single PVM can be informationally complete: one requires a set of different PVMs to nail down a density matrix. Historically, this led to the impression that the state vector was a \textit{source} of probabilities, as if conceptually it were a separate mathematical object: one would assign a state and generate some probabilities as one draws water from the well. In contrast, a single POVM can be informationally complete: assigning probabilities to such an IC-POVM is equivalent to assigning a quantum state \cite{Prugovecki1977InformationalCompleteness, Busch1991InformationalCompleteness, FuchsStacey2019Handbook}. The key technical condition is that an IC-POVM's effects $\{R_i\}$ must \emph{span} the $d^2$-dimensional space of Hermitian matrices. The upshot is that an IC-POVM allows one to rewrite \textit{any} quantum state $\rho$ as a probability distribution on its outcomes $P(R_i|\rho)$. They are the same mathematical object in two different representations: thus it is difficult to view the state as a \emph{source} of probabilities. Further, when we specify an interpretation of probability, such as subjective Bayesianism, which holds that probabilities are degrees of belief, then it is an immediate consequence e.g., that one can regard a quantum state as representing degrees of belief too: a quantum state can be exhibited entirely in terms of probabilities, and if those probabilities are a measure one's beliefs, then so is the quantum state. Nonclassicality rears its head in the coherence rules that relate one's beliefs across different experimental scenarios, a point emphasized by those of QBist school.

\section{The Church of Larger Hilbert Space}

As we have seen, POVMs represent the most general class of quantum measurements: the more traditional PVMs are just a special case. Not only do POVMs arise almost by mathematical inevitability when one considers the structure of quantum state space, but moreover they have played a pivotal role in modern developments in quantum theory. It would therefore seem uncontroversial to suggest that the POVM concept is the more fundamental one---except for the existence of several famous theorems, and a general mentality which often goes under the heading of the ``Church of the Larger Hilbert Space.''

To understand what worshippers at this church are getting at, let us return to our example of a state vector,
\begin{align}
    |\psi\rangle = \alpha |\text{alive}\rangle + \beta|\text{dead}\rangle,
\end{align}
assigned to Schr\"odinger's cat in the box. What happens if we wish to apply the quantum formalism to both the cat as well as the one who is going to open up the box and check whether the cat is dead or alive? Before the measurement, we might assign
\begin{align}
    |\psi \rangle = \Big(\alpha |\text{alive}\rangle + \beta|\text{dead}\rangle\Big) \otimes |\text{ready}\rangle,
\end{align}
where $\otimes$ is a mathematical operation called the tensor product for combining the states of two systems. The state $\ket{\text{ready}}$ is that of the measurement device prepared or ``ready" to perform a measurement. Textbook quantum mechanics also tells us that in the absence of observation, for an isolated system, we ought to update our state vector using a \emph{unitary} operator $|\psi^\prime\rangle = U|\psi\rangle$: this is the essential content of the Schr\"odinger equation. In fact, one can always realize a unitary so that
\begin{align}
\label{wigner}
    U|\psi\rangle = \alpha|\text{alive}\rangle \otimes |\text{observes alive}\rangle + \beta |\text{dead}\rangle \otimes |\text{observes dead}\rangle.
\end{align}
Eq. (\ref{wigner}) can be thought of as a model of ourselves measuring the cat from another observer's point of view (e.g., a Wigner-like superobserver). By the principle of ``crossing things out,'' if Wigner asks us whether we observed the cat alive or dead, and we say dead, Wigner ought to cross out any terms in which we say alive. But this term is $\alpha|\text{alive}\rangle \otimes |\text{observes alive}\rangle$, so Wigner also cross out the possibility that the cat itself is alive. Consequently, if Wigner steps in to measure the cat himself, it will be dead, as we promised. The same would hold if we had said alive, or even if Wigner measured the cat before measuring us. The \emph{entangled superposition} ensures that from Wigner's point of view, whatever we say ought to agree with the status of the cat \footnote{What makes the different from a classical correlation is the ability to make a measurement which can distinguish the state Eq. (\ref{wigner}) with certainty.}.

A new picture is emerging. From Wigner's point of view, our measurement of the cat is not a projection: it is a unitary evolution which keeps all possibilities in play until Wigner himself make a measurement. But why should Wigner be privileged in this way? From yet another point of view (e.g., Debbie), even his measurement might be formalized unitarily, leading to an entangled superposition of the three of us. Many have taken this regress to its ultimate limit, to the point of view of ``no one,'' and concluded that perhaps no projections need take place at all at the most foundational level: this is the many-worlds interpretation. All that is, was, or will be is contained in an enormous entangled superposition of all possibilities each of which is equally valid. In one possible world, corresponding to a term of the grand superposition, Wigner observes us saying ``alive" and the cat is alive and in another world corresponding to a different term, we are observed saying ``dead" and the cat is dead.

Whether one falls down this slippery slope depends largely on how one interprets the quantum formalism. If it is meant to model in some sense the relationship between observer and observed, then one may be content to leave the tension between unitary evolution and projection unresolved, since they correspond to two different ways one may relate to a system. But if the quantum formalism, in particular the state vector, is meant to offer an observer-independent description of reality, then the allure of endless dilation is difficult to ignore. Part of the reason is that it offers a ready answer to the meaning of superposition itself: that it represents a branching of worlds \cite{Everett1957RelativeState, Greaves2007Probability, SebensCarroll2018Probability}. This pattern of thought, that a mystery (e.g., why projections) can be resolved by extending the system under consideration (e.g., from the cat to the cat + observer) recurs again and again in the quantum literature. 

Indeed, the acceptance of POVMs as legitimate measurements is traditionally tied to the fact that one can always construct for any POVM a measurement model which is grounded in projective measurements on an extended system \cite[15]{fuchs2002}. (This is analogous to how one can lift unsharp classical measurements to sharp measurements by expanding the sample space.) This follows from a result known as Naimark's dilation theorem, which actually was worked out for purely mathematical reasons already in 1943 \cite{Neumark1943}. 
\begin{theorem}[Naimark's dilation theorem]
Let $\{E_i\}$ be a POVM on a Hilbert space $\mathcal{H}$. There always exist an isometry $V: \mathcal{H} \rightarrow \mathcal{H}^\prime$ to a larger Hilbert space $\mathcal{H}^\prime$ and a PVM $\{\Pi_i\}$ on $\mathcal{H}^\prime$ such that
\begin{align}
\label{naimark}
    P(E_i) = \tr(E_i \rho) = \tr(\Pi_i V \rho V^\dagger).
\end{align}
\end{theorem}
\noindent The idea is to show that a PVM on a larger Hilbert space gives the same probabilities as a POVM using the Born Rule. In operational terms, the isometry can be realized by adjoining an ancilla system, whether by direct sum or tensor product, unitarily evolving the system and ancilla together, and then performing the PVM on the ancilla. For example, to realize a measurement with $n$ outcomes, one can couple a target system with state $\rho$ and another system with a Hilbert space of dimension $n$ in the $|0\rangle\langle 0|$ state, update the joint system with a unitary, and then perform a PVM with $n$ outcomes on the ancilla, such that
\begin{align}
    P(E_i) = \tr(E_i \rho) = \tr\Big((I \otimes \Pi_i)U(\rho \otimes |0\rangle\langle 0|)U^\dagger\Big).
\end{align}
The core of the theorem involves the realization of this unitary. It is straightforward, in fact, to construct an appropriate unitary, although it is not uniquely defined \cite{DallaPozzaParis2017Naimark}. In other words, there are many choices of ancilla and unitary which give rise to the same POVM. The above model delivers the set of Kraus operators $\{K_i\}$ corresponding to an instrument, modeling the post-measurement update of the state $\rho$,
\begin{align}
    \rho^\prime = \frac{(I \otimes \Pi_i)U(\rho \otimes |0\rangle\langle 0|)U^\dagger(I \otimes \Pi_i)}{P(E_i)} = \frac{K_i \rho K_i^\dagger}{P(E_i)}.
\end{align}
It is tempting to conclude from this that projective measurements and unitary evolution, the two basic ingredients in the standard formalism, are really all we need. Any POVM in fact can be reduced to a PVM ``under the hood,'' so to speak, offering both an explanation and a justification for generalized measurements. One is even tempted to define POVMs as what projective measurements look like when one has restricted one's attention to a subsystem of a whole. Completing the picture, \textit{Ozawa's dilation theorem} shows that any quantum instrument, including those modeling continuous-in-time measurements, can be realized in exactly this way: by considering unitary evolution with an ``environment'' followed by a projective measurement \cite{Ozawa1984}.

There are several other closely related theorems. Suppose one has a multipartite quantum state, in the form of a density matrix on a tensor product Hilbert space, e.g., $\mathcal{H}_A \otimes \mathcal{H}_B$. One can restrict one's attention to one part of the system by marginalizing over the rest, obtaining a reduced density matrix for the part, e.g.,
\begin{align}
    \rho_A = \tr_B( \rho_{AB}).
\end{align}
This reduced density matrix is all that is necessary to calculate the probabilities for any measurement on $A$. A distinctive feature of quantum theory (and other nonclassical theories) is that a joint pure state can have mixed subsystems: so that as Schr\"odinger wrote, ``the best possible knowledge of a whole does not necessarily include the best possible knowledge of the parts'' \cite{schrodinger1935discussion}. When we introduced the density matrix concept, the motivating example was a situation where we have some uncertainty about which of several pure state preparations might have been performed. This is sometimes called a \emph{proper mixture}. But now we see another way that mixed states can arise: as partial states of a whole, which indeed, might be pure: these are sometimes called \emph{improper mixtures}. In fact, we have the following theorem \cite{Watrous2018QuantumInformation}.
\begin{theorem}[Purification]
Any density matrix can be obtained as the marginal of a suitable pure state on a bipartite system.
\end{theorem}
\noindent Thus any allegedly classical uncertainty about the state of a system can be modeled coherently by moving to a larger Hilbert space and considering only unitary operations. This is exactly analogous to when we considered one's measurement of a system to be an entangling operation from another point of view. 

Moreover, we have yet another theorem: Stinespring dilation theorem, which dates to the 1950's \cite{stinespring1955positive}. The most general form of a map, called a \emph{quantum channel}, which takes density matrices to density matrices, even when applied to a part of a multipartite system, is a so-called completely positive trace preserving map (CPTP). By the Kraus representation theorem \cite{Kraus1971}, any such map has the form
\begin{align}
    \mathcal{E}(\rho) = \sum_i K_i \rho K_i^\dagger.
\end{align}
Stinespring's dilation theorem says that any such map can be realized by adjoining an ancilla, performing a unitary on the whole, and then partial tracing out the ancilla.
\begin{theorem}[Stinespring's dilation theorem]
Let $\mathcal{E}$ be a CPTP map on a Hilbert space $\mathcal{H}$. Then there exists an isometry $V: \mathcal{H} \rightarrow \mathcal{H}^\prime$ such that,
\begin{align}
    \mathcal{E}(\rho) = \tr_{\text{ancilla}}(V \rho V^\dagger).
\end{align}
\end{theorem}
\noindent In this way, the most general form of maps between quantum states, that is, quantum channels, can always be understood as arising e.g., from the interaction of a system with its environment, followed by restricting one's attention to the system itself.

We thus have an interpretative challenge. We began with quantum states in the form of state vectors $|\psi\rangle$, and two forms of state updating: on the one hand, unitary evolution in the absence of measurement, and projections upon performing a PVM. We then expanded our horizons to encompass the more general form of a quantum state, the density matrix. From a density matrix point of view, the natural notion of a state update is a quantum channel and the natural notion of a measurement is a POVM. But now we learn that any POVM can be obtained from unitary evolution on a larger system followed by a PVM, and in fact, the Kraus update on the system specified by a instrument can be obtained thereafter by simply marginalizing over the ancilla. So maybe pure states and unitary evolution are all we need after all? If one finds this intuition appealing, then maybe one ought to worship at the`` Church of Larger Hilbert Space.''

In a 2008 lecture \cite{bennett_talk}, Charlie Bennett invokes this habit of thought, writing,
\begin{quote}
This is the name given by John Smolin\footnote{Quoted already in \cite{lo2001}.} to the habit of always thinking of a mixed state as a pure state of some larger system; and of any nonunitary evolution as being embedded in some unitary evolution of a larger system: No one can stop us
from thinking this way; and Church members find it satisfying and helpful to their intuition.

This doctrine only makes sense in a quantum context; where because of entanglement a pure whole can have impure parts: Classically; a whole can be no purer than its most impure part. (Cf. Biblical view of impurity: If thy eye offend thee, cast it out.) But this does not bother Church members; who tend to believe that the classical (including Biblical) world is an emergent
phenomenon from an underlying quantum reality
\end{quote}
\noindent Indeed, it is due to the three theorems we have just surveyed that Bennett can claim, ``no one can stop us from thinking this way.'' Crucial to the orientation of such churchgoers is the idea that the classical world ``is an emergent phenomenon from an underlying quantum reality.'' The goal for such believers is to begin e.g, with a model of the universe as a pure state with specified dynamics, and from this ontological starting place, investigate how the world might appear classically to observers living in such a world. Metaphysical commitments aside, the existence of Naimark's theorem played a key role in inducing the community to accept generalized measurements at all, and it has led to a common point of view that ``really'' any generalized measurement is just a projective measurement under the hood. A projective measurement, as we recall, preserves the intuition that measurements are repeatable, that they leave the system in a definite state, and that the outcomes are disjoint in some sense, which is a profound idealization in the best of circumstances.\footnote{It is no longer assumed that any measurement is truly ``sharp" \cite{Spekkens2014}. The observation of an exact outcome is as incredible as the belief that a pointer variable corresponds to a single exact position.} As such, the claim strikes a chord with the intuition that quantum measurement theory is reducible in character to classical measurement theory. For devotees of the Church of Larger Hilbert Space, this is a convenient point of view. One may take the Naimark theorem to be a confirmation that the proper way to resolve interpretative problems is to embed one's system in a larger environment. The view that one should dilate the system pairs then with the impulse that POVMs are reducible to projective measurements, the latter which serves as the explanation and justification of the former.

\section{The Church of the Smaller Hilbert space}

Like any good church, this one has its rival denomination: we recommend Matt Leifer's humorous \emph{Ten commandments of the Church of the Smaller Hilbert space} \cite{mattleiferChurchSmaller} for a concise enumeration of the competing dogma.
A devotee of this latter church might argue as follows. Certainly, Naimark's theorem is powerful in practice. On most of today's quantum computers, the programmer is offered a set of qubits which are promised to be in the $|0\rangle$ state. One is then able to trigger a sequence of unitary gates chosen from a restricted palette, upon which a single projective measurement $\{|0\rangle\langle 0|, |1\rangle\langle 1|\}$ is performed on each qubit, and the outcomes are recorded. On the one hand, the Solvay-Kitaev theorem reassures us that any unitary $U$ can be approximated using a sufficiently rich set of single and two qubit unitaries \cite{DawsonNielsen2006SolovayKitaev}. On the other, the Naimark theorem guarantees that one may realize any generalized measurement in this way \cite{Neumark1943}, and if one wants to realize a specified POVM on a qubit-based quantum computer today, this is how one will proceed. And this is the decisive point: a different technological paradigm would motivate another mode of thinking. Indeed, the central contention of this church is that quantum theory is best understood as a tool for building models, or examining the consistency of one's models in light of nonclassicality, and the Churchgoers of the Larger Hilbert space commit a heresy by confusing their model with reality. Rather than trying to understand how the classical world emerges from an underlying quantum reality, those who worship at the smaller church tend to view quantum mechanics more operationally. In place of understanding physics as the attempt to guess nature's true Hamiltonian, they might regard physics is an enterprise of model-making, statistics collecting, of making gambles and checking their consistency. Indeed, they are predisposed to take not unitary evolution, but measurements themselves as fundamental, rather than trying to explain measurement without measurement. In particular, the view is that quantum mechanics is a species of probability theory, a position taken to its ultimate extreme by the QBists \cite{Fuchs2023QBismWhereNext}. 

Indeed, writing the Born rule in its general form $P(E|\rho) = \tr(E \rho)$ makes something clear which is hidden in the state-vector formalism: that the probability is given by the action of a linear functional (the effect) on a vector (the state). In fact, this is in perfect analogy to the law of total probability in classical probability theory, 
\begin{align}
    P(E)=\sum_j P(E|\lambda_j)P(\lambda_j),
\end{align}
where the classical state is just a probability distribution over hidden variables $\{\lambda_i\}$ and an effect is just a conditional distribution, or response function. The difference between classical and quantum from this point of view lies in the geometry. A recognition of this analogy from the 1960's on has led to the development of so called \emph{convex operational theories} or in the 21st century, \emph{generalized probabilistic theories} \cite{Mueller2021ProbabilisticTheories, Plavala2023GPTs, wilce2025generalizedprobabilitytheorynotes}. In such theories, probabilities are given by linear functionals acting on vectors, but the choice of state and effect space is left to the user. For example, instead of a simplex or a sphere, why not a cube---or something more exotic? In quantum foundations, such foil theories are studied for a variety of reasons: researchers may begin with a geometry and derive the operational consequences, or instead begin from some principles and narrowing down the possible geometries compatible with them. This has been enormously productive in helping to characterize quantum theory itself in the space of possible theories. Indeed, rather than taking the quantum formalism for granted, and then reading metaphysical meaning into it, as in the many-worlds picture, this parallel tradition in quantum foundations instead pokes and prods the theory itself, in order to better see around it: for just a few examples, see \cite{Barrett2007Information, BarnumEtAl2007Broadcasting,MasanesMueller2011Derivation, Chiribella2011}. Fundamental to this idea is that quantum theory is at its core a method of calculating probabilities without any commitment to an underlying ontology.

We fully confess to being card-carrying members of the Church of the Smaller Hilbert space. But it is not a matter of pure faith! We now turn to deflating several common misconceptions of POVMs with the hope of showing that ``purification ideology'' \cite{dariano2020} is not at all a necessary consequence of allowing these measurements into the core of the quantum formalism. In particular, we bust the following myths:
\begin{enumerate}
\item POVMs require ancillas for for implementation (i.e., one \emph{must} dilate the system using Naimark's extension).
\item  POVM is a just fuzzy PVM. 
\item The ancilla in a Naimark dilation represents the apparatus, or something external to the system.
\item Given an scenario where one considers many POVMs, they can all be jointly dilated in such a way that preserves all relevant equivalences.
\item  A POVM is incomplete without a measurement model.
\item Naimark dilations are specifically quantum mechanical.
\end{enumerate}

\subsection{POVMs do not require ancillas; or, on simulatability}

The first myth we deflate is that a POVM must \emph{necessarily} be implemented by a corresponding PVM via a Naimark dilation---a surprisingly common point of view. In fact, the literature has considered more generally the degree to which a quantum measurement, or a set of them, can \emph{simulate} another. For instance, if one allows for postselection, that is, the possibility of an unsuccessful run, any POVM can be simulated using only projective measurements on the original system, without any dilation---albeit without any freedom in post-measurement state \cite{Oszmaniec2019}. The algorithm is straightforward: one takes the POVM elements $\{E_i\}$ and refines each higher rank effect using the spectral decomposition $E_i = \sum_j \lambda_{ij}\Pi_{ij}$, where $\Pi_{ij}$ are a rank-1 projectors. Now let $F_{ij} = \lambda_{ij}\Pi_{ij}$. Since $\sum_{ij} F_{ij} = I$, taking the trace of both sides, tells us that $q_{ij} = \lambda_{ij}/d$ is a probability distribution. We then randomly select an $(i,j)$ with probability $q_{ij}$, and perform the PVM $\{\Pi_{ij}, I - \Pi_{ij}\}$. If we get the first outcome, we output $(i,j)$: otherwise, we accept the ``failure,'' and throw out the run. After many trials, and coarse graining over the outcomes corresponding to each original effect, we reproduce the statistics of the original POVM. The probability of a successful measurement is $1/d$, and in fact this is optimal in the worst case. 

On the other hand, if one wishes to realize the original POVM exactly, \cite{Oszmaniec2017} shows that not every POVM is perfectly simulable by projective measurements on the original system alone (plus classical randomness and postprocessing). Yet every POVM \emph{can} be realized by classical randomization of projective measurements on the system plus an ancilla of the same dimension: this improves the usual Naimark recipe where the dimension of dilated Hilbert space is the number of outcomes of the POVM. Even better, any POVM with a discrete set of outcomes can be implemented using one dimensional quantum walks with a two dimensional ``coin'' ancilla \cite{li2019, Wang2023}. In the other direction, dropping the ancilla, but not demanding perfect projectivity, \cite{carmeli2011, kalev2012} shows that conjugate observables can be jointly measured through sequential measurements on a single system.

A more general framework is necessary for understanding the degree to which measurements can be simulated by others \cite{Guerini2017, filippov2018}. For example, a set of POVMs is jointly measurable if and only if it can be simulated by a single measurement \cite{Brinster2026}. These results provide a certification for the non-projectivity of a measurement, not just for POVMs themselves, but also instruments more generally \cite{Leppjrvi2024, Khandelwal2025}. The decisive argument is then: suppose one can implement a POVM and are independently able to certify the Hilbert space dimension of the system: one can then exclude the hypothesis that the POVM was implemented via a Naimark dilation. For instance, \cite{Gmez2016} certified experimentally a nonprojective qubit measurement in this way. The same point is made in \cite{Tavakoli2020} again in the qubit setting, and in the qudit setting in \cite{Martnez2022}.

\subsection{A POVM is not just a fuzzy PVM}

We next target the commonplace notion that a POVM is just a ``fuzzy'' or ``noisy'' projective measurement. Often when this idea is expressed, it is not usually to suggest that PVMs are more fundamental---far from it! Rather the suggestion is that POVMs model the actual measurements performed in practice whereas PVMs are an unattainable theoretical ideal. The latter is certainly the case: any real experiment is subject to some degree of imperfection. The idea of a measurement which is perfectly repeatable, giving the same outcome exactly 100\% of the time, is at best a hope and a prayer, and it is only through extreme contrivance that anything like that can be achieved.  For example, consider a common scheme for measuring a superconducting qubit by dispersively coupling it to a driven microwave cavity. The PVM $\{|0\rangle \langle 0|, |1\rangle\langle 1|\}$ is in fact implemented by continuous weak monitoring, modeled by a continuous-in-time instrument and associated POVM. In other words, the PVM which reads out ``0'' or ``1'' from the qubit is only realized approximately in the long-time limit \cite{Gambetta2008,Murch2013, Weber2016}. 

In this example, the POVM is actually achieved (continuously in time), and the PVM emerges approximately: it is therefore fair to say in this case that the qubit readout measurement is a fuzzy projective measurement. But it is simply not true that \emph{every} POVM is a fuzzy PVM. For example, the coherent state POVM implements a simultaneous measurement of position \emph{and} momentum with as little uncertainty as possible compatible with the canonical commutation relations \cite{Arthurs1965}\footnote{We will return to the subject of such measurements in the sequel}. There is no way to view such a measurement as a noisy version of either a position or momentum measurement. The precise conditions which license an interpretation of POVM in terms of an underlying PVM is given in \cite{Ali2009, Beneduci2016}. A POVM is called \emph{commutative} essentially if all its elements commute: PVMs are such a case. It turns out that a POVM is commutative if and only if it is the smearing of a PVM in a suitably defined sense. Otherwise, however, general POVMs \emph{cannot} be interpreted in terms of an underlying sharp observable and classical imprecision about its outcomes.

\subsection{The ancilla is not always an external system}

Let us grant that a measurement model exists in the form of a Naimark dilation. The ancilla may not be something added to the picture, e.g., by the apparatus, but may be part of the system already. For example, a particle zipping through a Stern-Gerlach apparatus has its position degree of freedom entangled with its spin degree of freedom. Consider two wavepackets corresponding to the particle being deflected up or down. If they are not overlapping, then a PVM measurement of position can be regarded as a PVM measurement of spin; to the extent that the wavepackets are overlapping, a PVM measurement of position can be regard as a POVM measurement of the spin \cite[Sec.~4]{Busch1998}. But either way, the position degree of freedom is not something we had to add to the particle: it already had it!

Another example comes from considering an atom with an electron spin and a nuclear spin, both spin-$\tfrac12$. We might, for very general reasons, be interested in measuring the correlations between spin observables for the electron and nuclear spins,
\begin{align}
A=\sigma_x^{(e)}\otimes\sigma_x^{(n)},\qquad
B=\sigma_z^{(e)}\otimes\sigma_z^{(n)}.
\end{align}
In fact these commute, and so are jointly measurable: their joint eigenvectors are the four Bell states. The joint outcomes $a,b=\pm1$ therefore define a four-outcome PVM, with
\begin{align}
\Pi_{ab}&=\frac14(I+aA)(I+bB)\\
&=\frac14\left[I+a\sigma_x^{(e)}\otimes\sigma_x^{(n)}
-ab\sigma_y^{(e)}\otimes\sigma_y^{(n)}
+b\sigma_z^{(e)}\otimes\sigma_z^{(n)}\right].
\end{align}
Now suppose that the nuclear spin is independently prepared according to a fixed pure state $\rho_n$ with Bloch vector $(1,1,1)/\sqrt{3}$. Considered as a measurement on the \emph{electron spin} \cite[Sec.~3.2]{Paris2012}, we find a POVM with elements
\begin{align}
E_{ab}=\operatorname{tr}_n[(I\otimes\rho_n)\Pi_{ab}]
=\frac14\left[I+\frac{a\sigma_x-ab\sigma_y+b\sigma_z}{\sqrt{3}}\right].
\end{align}
The four unit Bloch vectors $(a,-ab,b)/\sqrt{3}$ form a regular tetrahedron: in fact, this measurement is an example of a symmetric informationally complete POVM \cite{Renes2004}. There are thus two readings of the same story: on the one hand, measuring correlations between the spins; on the other hand, realizing a SIC-POVM on the electron spin. Both are of independent interest. Indeed, we can compare this to the experiment of \cite{stricker2022}. In that study, a SIC was realized experimentally on an ion trap qubit by using two higher energy states of a calcium ion. After the appropriate pulse, an energy PVM is realized on the four state system, which implements the SIC on qubit spanned by the first two energy levels. Again, the ancilla is not something ``added'' to the system: it already had the higher energy levels, and one might be just as interested in measuring the energy as the SIC.

Finally, we are thankful to Bill Wootters who communicated the next example to Chris Fuchs.
\begin{quote}
A photon impinges on a piece of glass at the Brewster angle.  If it reflects off the glass, it is guaranteed to have a certain polarization.  If it passes through the glass, we let it encounter a polarizing beamsplitter (oriented, say, at 45 degrees to the polarization basis defined by the glass).  There are three detectors: one for the reflected path and two for the two outgoing paths from the polarizing beamsplitter.  The whole arrangement effects a three-outcome POVM.  What's the ancilla?  It's the photon's momentum degree of freedom.  But that degree of freedom was not something we had to add.  The photon already had it.  

I suppose one could argue that in order to analyze this measurement, we need an understanding of the coupling between the photon's polarization and its momentum.  But don't we also need that understanding to analyze a simple orthogonal measurement effected just by a polarizing beam-splitter and two detectors?  So in what important way is the three-outcome POVM different from the two-outcome orthogonal measurement?
\end{quote}

\subsection{Joint measurability: or, the failure of joint dilations}

Perhaps one of the most decisive arguments against PVM-fundamentalism is given by Heunen, Fritz, and Reyes \cite{Heunen2014}. As we have seen, any POVM can be dilated into a PVM on a larger Hilbert space. But consider a family of several POVMs. A key feature of nonclassical models, including quantum theory, is that not all measurements are measurable \emph{jointly}. The authors of the aforementioned paper show that \emph{Naimark dilations cannot in general respect the relations of joint measurability of the original POVMs}. The argument is straightforward, and we endeavor to give the sense of it below.

We will call a family of POVMs \emph{jointly measureable} if a joint POVM exists for which the individual POVMs are marginals. For example, $\{E_i\}$ and $\{F_j\}$ are jointly measurable just when there exists some POVM $\{J_{ij}\}$ such that
\begin{align}
E_i = \sum_j J_{ij} && F_j = \sum_i J_{ij}.
\end{align}
In other words, both $\{E_i\}$ and $\{F_j\}$ can be understood as alternative coarse-grainings of a single underlying measurement $\{J_{ij}\}$. For PVMs, the condition of joint measurability can be expressed equivalently in terms of the corresponding Hermitian observables. Recall that if $A$ is a Hermitian matrix, then the projectors $\{\Pi_i\}$ onto its eigenspaces form a PVM, and the outcomes can be identified with the corresponding eigenvalues. $A$ and $B$ are jointly measurable just when $[A,B] = 0$, where the brackets denote the commutator $AB-BA$. In particular, joint measurability for PVMs is a \emph{pairwise} relation: so if $[A,B]=[B,C]=[A,C]=0$, then $A,B,C$ are all jointly measurable. 

As we have seen, the Naimark dilation theorem tells us that for any POVM $\{E_i\}$ on a Hilbert space $\mathcal{H}$, there always exists an isometry to a larger Hilbert space $V:\mathcal{H} \rightarrow \mathcal{H}^\prime$ and a PVM $\{\Pi_i\}$ on $\mathcal{H}^\prime$ such that $E_i = V^\dagger \Pi_i V$. In particular, $P(E_i|\rho) = \tr(E_i \rho) = \tr(\Pi_i V \rho V^\dagger) =\tr(\Pi_i \rho^\prime)= P(\Pi_i|\rho^\prime)$, where $\rho^\prime$ is a dilated state on $\mathcal{H}^\prime$. We will say that POVMs $\{E_i\}$ and $\{F_j\}$ are \emph{jointly dilatable} if there exists a single PVM $\{\Pi_{ij}\}$ on a larger Hilbert space and a single isometry $V:\mathcal{H}\rightarrow\mathcal{H}^\prime$ such that
\begin{align}
E_i = \sum_j V^\dagger \Pi_{ij} V && F_j = \sum_i V^\dagger \Pi_{ij} V.
\end{align}
The definition can be extended, of course, to any number of POVMs. The meaning is that if $\{E_i\}$ and $\{F_j\}$ are jointly dilatable, then they can be implemented by adjoining a single ancilla, performing a single unitary, followed by a single projective measurement $\{\Pi_{ij}\}$ such that $\{E_i\}$ and $\{F_j\}$ correspond to two different coarse-grainings. By the same token, however, $\{E_i\}$ and $\{F_j\}$ are realized by two jointly measurable PVMs, and as we observed above, this is equivalent to measuring two Hermitian observables which commute (or $n$ such observables which pairwise commute). 

Now suppose one has three POVMs $\{E_i\}$, $\{F_j\}$, $\{G_k\}$ which are jointly measurable: then there exists a single dilation such that all three are realized with a single PVM $\{\Pi_{ijk}\}$. But even for a qubit, there exists a set of three POVMs each \emph{pair} of which is jointly measurable, but not all three together \cite{Heinosaari2008, Liang2011}. If one defines a POVM for each pair, then one can construct a dilated PVM for each pair. However, suppose we were able to dilate the three POVMs individually into three PVMs such that each pair would be jointly measurable. But for PVMs, joint measurability is a pairwise relation, and so this would imply that \textit{all three} PVMs are jointly measurable: a contradiction! The problem is that pairwise joint measurability for PVMs implies the joint measurability of the entire set, but pairwise joint measurability for POVMs does not. We conclude that at best we can jointly dilate each pair, but not all three together in a way that preserves their relations of joint measurability. This puts strong constraints on the idea that individual POVMs can be treated as dilated PVMs.

As the authors themselves write, their theorem can be interpreted as a ``warning against an unreflected belief in the `church of the larger Hilbert space.'" Any POVM in isolation can be given a Naimark dilation, but a family of POVMs cannot in general be dilated together while preserving their joint measurability relations. This is of fundamental importance in contextuality scenarios in which the outcome of a particular measurement appears to depend on the agent's free choice of which other measurements to make, effectively, at the same time. Clearly, such measurements must be jointly measurable for such scenarios to get off the ground.

\subsection{Measurement models are additions, not subtractions}

One reason Naimark dilations are appealing is that they appear to give a \emph{measurement model} for a POVM. There is no denying that such models may be useful. For example, the primitives offered to the programmer of a quantum computer are simple unitary gates, corresponding to pulse sequences, acting on one or two qubits, followed by Pauli $Z$ measurements at the end of a circuit. If one wishes to realize a particular POVM, the challenge is to prepare an ancilla state and perform a properly compiled unitary such that the final $Z$ measurements can be interpreted as realizing the POVM. To take another example, in a Stern-Gerlach experiment, one may want to model not only the spin measurement, but the interaction of the spin degrees of freedom with the position degrees of freedom, followed by a projective measurement of the latter. It is tempting to claim that one does not even understand a measurement until one has a model of the measurement process given in quantum mechanical terms. From this point of view, a POVM cannot be fundamental because it does not specify a measurement model: a POVM must be given a grounding and an explanation in such a model, which in practice, usually bottoms out at a PVM. Stuck in this way of thinking, it is difficult even to conceptualize how POVM could be understood as fundamental. To add to the difficulty, recall that a POVM does not specify a post-measurement update: in contrast, a Naimark dilation gives both a measurement model and through it, a set of Kraus operators specifying such an update.

 First, let us make it plausible that a measurement can be understood without specifying a measurement model: we foreground instead something more basic: the experimenter's beliefs about measurement outcomes. To this end, let us recall the idea informational completeness. We saw that if we have an IC-POVM $\{R_i\}$, then assigning probabilities $P(R_i|\rho)$ is equivalent to assigning a density matrix $\rho$. The key condition is that $\{R_i\}$ forms a spanning set for the $d^2$-dimensional operator space. Similarly, let $\{\sigma_i\}$ be a spanning set of quantum states. By the same sort of argument, it is clear that assigning conditional probabilities $P(E|\sigma_i)$ is equivalent to assigning a POVM element $E$. In fact, it is common in the QBist literature to combine these two constructions, that is, to contemplate a \emph{reference measurement} consisting of an IC-POVM $\{R_i\}$ and a set of post-measurement reference states $\{\sigma_i\}$ \cite{DeBrota2020, Fuchs2023QBismWhereNext, weiss2026redesigningquantumtheory}: the state $\sigma_i$ is prepared conditional on outcome $R_i$. Since $\{\sigma_i\}$ form a spanning set,  we can expand $\rho = \sum_i \alpha_j \sigma_j$ in terms of reference states. Then
\begin{align}
   P(R_i|\rho) =  \tr(R_i \rho) = \sum_j \alpha_j \tr(R_i \sigma_j) = \sum_j P(R_i|R_j)\alpha_j,
\end{align}
where we have written $P(R_i|R_j) = \tr(R_i\sigma_j)$ for the probability of obtaining a reference outcome $R_i$ conditional on previously obtaining reference outcome $R_j$. If the matrix whose entries are $P(R_i|R_j)$ is invertible, then taking $\Phi$ to be its inverse\footnote{Otherwise one may consider any $\{1\}$-inverse.}, we have $\alpha_i = \sum_{j}\Phi_{ij} P(R_j|\rho) $, so that, for any POVM $\{E_i\}$ and state $\rho$,
\begin{align}
    P(E_i|\rho) = \tr(E_i \rho) = \sum_{jk}P(E_i|R_j)\Phi_{jk} P(R_k|\rho),
\end{align}
where the conditional probabilities $P(E_i|R)$ characterize the effects with respect to the reference states; $P(R_i|\rho)$ characterize the state with respect to the reference effects; and $\Phi$ is a (generalized) inverse of the conditional probability matrix which characterizes the reference measurement itself. The Born rule here appears as a gentle modification of the law of total probability, controlled by the \emph{Born matrix} $\Phi$. In this form, it can be easily understood as a \emph{consistency rule}: one's probability assignments across these experimental contexts ought to hang together in precisely this way. 

Now from a measurement-model-first point of view, we would begin by specifying a Hilbert space for the apparatus, along with a Hamiltonian giving the dynamics between the apparatus and the system, and finally a PVM on the larger Hilbert space, so that we can calculate the POVM elements induced on the smaller Hilbert space. Instead, using a reference measurement, we can consider more directly our beliefs about measurement outcomes. We can characterize any measurement by feeding in an IC set of states: the conditional probabilities $P(E_i|R_j)$ \emph{are} the POVM elements $\{E_i\}$ expressed in the coordinate system determined by the reference states. In principle, we do not need a Hilbert space representation of $\{E_i\}$ at all: if we have characterized a quantum state $\rho$ with respect to the reference measurement, then the content of the Born rule is that $P(E_i|\rho) = \sum_{jk}P(E_i|R_j)\Phi_{jk} P(R_k|\rho)$, where $\Phi$ depends on the measurement's own self-characterization. What is primary, from this point of view, are an agent's expectations, expressed in probabilities, across different experiments, and how they hang together. The POVM itself appears here as $P(E_i|R_j)$: nothing other than a conditional probability matrix, just as in classical probability! Nonclassicality manifests in the presence of the matrix $\Phi$, and the fact that while all states and effects can be translated into probability distributions, not all distributions correspond to states and effects \cite{weiss2026redesigningquantumtheory}. But from an operational point of view, that is irrelevant. After specifying a reference measurement, a POVM is nothing other than a conditional probability matrix, directly expressing the agent's beliefs about the outcomes of the measurement given the reference states over which they can exert control.

In this way, any measurement can be fully characterized in probabilistic terms without any need of a ``measurement model.'' This is arguably the more fundamental point of view: the character of states and measurements are both grounded in an agent's beliefs, and the Born rule can be understood as a way of cashing out how these beliefs should hang together with respect to (an arbitrary) choice of reference procedure. The result of a measurement is a raw datum appreciated by some agent against a horizon of expectations, formalized by e.g., the conditional probabilities with characterize the measurement, the probabilities which characterize the state, and so forth \cite{wiltsche2026limitgroundqbismscientific}. From this point of view, a measurement model is an \emph{addition} to the agent's mesh of beliefs. This is in contrast to the ``reductionist'' impulse, which would require any POVM to be grounded and so justified through such a model, reducing any POVM to a PVM. If the agent has reason to extend their beliefs to incorporate the apparatus itself, for instance, to calibrate it, to understand why it might be failing, and so on, then this simply adds to the agent's mesh of beliefs, and crucially, this addition must be consistent with the more primary beliefs, captured by the reference, regarding the measurement which is to be modeled. In theory, one often moves in the opposite direction, beginning with a measurement model, and calculating POVM elements, and then using the Born rule to calculate probabilities. But in practice, one must characterize one's measurements experimentally: what is more primary are an agent's probabilities and how they mesh together across the different experimental scenarios they can consider. 

The above considerations may be related to the phenomenological character of the content of a measurement outcome. In this connection, Von Neumann leads a provocative discussion of measurement in his \emph{Foundations} \cite{vonNeumann1955}. In a Stern-Gerlach experiment, arguably we do not measure spin, we measure the position of the particle after it has been coupled to the spin. And by the same token, we do not measure the position of the particle; we measure a dot on the plate after the position of the particle has coupled to the atoms in the plate. But then we do not measure the dot on the plate, we measure the photons which impinged on it. But we do not measure the photons, we measure the neurons firing that the photons trigger... and so on, until we reach, as von Neumann writes, the abstract Ego of the observer. But is this reductio sensible? Quantum mechanically, each step can be regarded as an entangling interaction with yet further ancillas. At each stage, the pivot to another description of ``what is really happening" is portrayed as unproblematic, necessary, or inevitable, as if there is a ``true" ancilla. But as von Neumann points out, the quantum formalism is compatible with supposing that the ``actual'' measurement takes place at any point along the chain. As we have seen, we can represent it in terms of a POVM on what is then regarded as the system. The real crux of the thought experiment, however, is that we experience the result of a spin measurement \emph{as} the result of a measurement on the spin itself. We may be able to ``dilate'' our understanding, adding more to the picture, if the finer details demand our attention for some reason, in which case the same measurement is understood as a measurement not of spin, but of position, or something ever more complicated. The point is, however, that when we make a well calibrated spin measurement, such that from its outcomes we can make all usual judgments about the results of further spin measurements in different directions, it is fair to say we are ``measuring spin.'' 

Regarding this point, metrologists and historians of science often point out that measurements do not necessarily measure the category they say they measure \cite{Chang2004}. However, this does not imply that one is able to back out of a measurement process to find the \textit{correct} category, a move that entails leaving behind the physics altogether. It is rather a statement about theory-dependence: the category of measurement is itself a judgment made from the perspective of the theoretical architecture suitably refined to a context. A measurement model is an addition to this judgment, and not a reduction of it to something else. In some cases, the insistence on another model is actually an extra-theoretical appeal to another story about the phenomena, one not quite authorized by the physical machinery we possess, in which case it is actually a disguised complaint about the physics on offer. 

In fact, the same argument can be made regarding dynamics itself. It is a common, and highly successful strategy historically, to view the specification of the Hamiltonian or Lagrangian as the ultimate expression of physics. But the same argument can be made that such structures ought to be regarded as ``additions.'' For instance, suppose one is interested in a quantum channel $\mathcal{E}$. One can characterize it by sandwiching it between two reference measurements. In other words, the channel can characterized completely by the conditional probabilities $ P(R_i|\mathcal{E}(\sigma_j)) = \tr(R_i \mathcal{E}(\sigma_j)) $: indeed, the action of the channel on a state $\rho$ can then be expressed entirely in terms of probabilities,
\begin{align}
   P(R|\mathcal{E}(\rho)) = P(R|\mathcal{E}(\sigma)) \Phi P(R|\rho).
\end{align}
More general Kraus updates can be understood as substochastic maps, which sum to a stochastic map. In particular, unitary evolution can itself be understood directly in terms of these probabilities which characterize it with respect to the reference measurement. The specification of a ``model'' for it, that is, a Hamiltonian, is best regarded as an addition to one's mesh of beliefs, not an ontological reduction. Moreover, the very idea of dynamics itself, as expressing autonomous changes in time, can be dissolved into an agent's judgment of indifference regarding certain intermediate measurements they might make \cite{DeBrotaFuchsSchack2024Dynamics}.

Indeed, it is not just that one need not have a measurement model given in quantum mechanical terms for a complete notion of measurement; we submit that one cannot even \textit{presuppose} such a model as necessary for physical dynamics, because the concept of dynamics is dependent on the physical theory. One may have a feeling that, e.g., dynamics is ``missing" from a POVM, as if there were already an antecedent account of what physics is or should be independently of quantum mechanics. Indeed, it is common to appeal to an antecedent pre-theoretical account of something as anchoring explanation, despite the fact that the \textit{order} of explanation runs in reverse. For example, a familiar loop in the history of science is that one describes ``the facts of observation," but in the course of theory development, those same ``facts" are re-accounted for by the physical formalism, in which case their ontological status is displaced and relocated. The account of what is happening that arises from existing quantum mechanical resources does not, then, presuppose the nature and form of the measurement model. We argue that any specific dynamical model is, in fact, secondary or an addition to, the concept of measurement. From there, the debate diverges in its usual way to the interpretations, each of which have their own ideas about measurement. 

For example, we inherit a notion of dynamics from the context of bodies subjected to forces. Many-body interactions are, in a deep sense, the standard template of a dynamical model. Yet Paul Dirac once observed that dynamics in quantum mechanics looks classical in form, but is quite detached from physical observation \cite[3-4]{Dirac1948}. This is one of the great switcheroos of quantum mechanics: the concept of dynamics is displaced to a level of description that is quite unlike the situations in which one would assign a classical Hamiltonian. In other words, classical dynamics can be viewed (in the simplest case) as forces between particles taking trajectories, which forces cause bending of those trajectories. But quantum mechanically, dynamics amounts to ``evolving'' operators without a clear notion in general of force or trajectory. So what kind of explanation does a quantum mechanical measurement model really provide? 

In other words, if we insist on a mental picture of ``interaction,'' then we are in a regime of continuous observation: but that is precisely not the regime of unitary evolution. So in what sense does quantum dynamics preserve the metaphysical intuitions of its classical counterpart? The line in the sand is whether one should kick the concept of dynamics upstairs, restoring a classical sense of form if not content, or if one should shift one's ontological priorities. Classical dynamics puts the question of ``what's really going on" to individual systems, imbuing them with a narrative regardless of context: the particle has its properties and relations which determine its past and future. The other approach is to relocate the narrative of ``what is going on" to another aspect of the formalism, e.g., as many quantum interpretations de-emphasize the objectivity of individual measurement events, a classic ontological desideratum of empiricism. There is no a priori reason to favor one move over the other, for the same reason that without relativity, one could not have known to not endow an absolute time with ontological structure. Ordinary scientific explanation is typically \textit{heterogeneous} with respect to phenomena. That is, the objectivity of dynamics is not explained by treating dynamics itself as a state of affairs, but rather by going ``upstream" to another order of explanation (another objective aspect of the world if one likes) that \textit{situates} dynamics itself, often prompting a reinterpretation of the concept being modeled by the theory. For example, a classical interpretation of dynamics would have made more sense had quantum mechanics turned out to be contiguous with classical physics. It would have also have made sense if there was a clean break between classical and quantum, where the former gave the dynamics of actuality, the latter of possibility \cite{Heisenberg1955, Jammer1974}. However, the line between the regimes is blurred in the following way: the physics that underwrites the equations we normally label as ``dynamical" calls into question the motivation and interpretation of the concept, in which case, at best, such structures ought to be regarded as ``additions.'' 

However, this problem is not insurmountable. As we have seen, when we introduce a reference measurement, we can characterize not only states and effects, but also quantum channels, including unitary evolution, directly in terms of probability assignments. Indeed, assigning a probability distribution to a system \textit{identifies it} as an apparatus within an agent's context for a measurement. For Bohr, the apparatus would have been presupposed, as would the joint state evolution when it becomes entangled with another system \cite{fuchs2018}. The description of this situation would be then elaborated in terms of microstructure: for example, an ensemble of particles interacting with another ensemble. Less important than the impersonal nature of the interaction is the status of the objects as \textit{given} prior to elaboration. The order of explanation is subtly reversed as part of the state assignment itself concerns the apparatus, the appropriateness of modeling the phenomena as an instrument which exhibits particle-like behavior. In other words, the measurement model always comes later in the analysis. A state assignment is, in part, a \textit{categorical} assessment about something. What quantum mechanics does is draw attention to the fact that we do not have a pre-theoretical story to attribute to the phenomenon of interest.

\subsection{Naimark dilations are not quantum}

Finally, we argue that Naimark dilations, and the conceptual issues surrounding the relationship between sharp and unsharp measurements are not even specifically quantum mechanical in nature---they arise already in classical measurement theory. Ironically, it is in classical measurement theory that any unsharp measurement can always be viewed as a sharp measurement afflicted with noise (i.e., from an apparatus). In contrast, as we have seen, in quantum theory unsharp measurements \emph{cannot} be viewed as noisy sharp measurements. Thus one cannot cleanly separate what is intrinsic to the system and what is added by the apparatus. But this separation, we shall see, is arguably what motivates viewing sharp measurements as fundamental! So the very nonclassicality of quantum theory urges one to view unsharp measurements (POVMs) as just as fundamental as sharp measurements (PVMs).

We remind the reader that classical measurement theory rests on many commonsense intuitions about ordinary objects: they have distinct properties, our access to them is in principle unfettered, and we can represent or at least imagine a hypothetical measurement that reveals all their properties. Indeed, a common interpretation of the term ``classical" just is the idea of a \textit{global sample space} populated with physical variables, all of which have definite values. However, classical measurement theories are nuanced enough to allow for the possibility that our access to the world is mediated in some way. Some sources of uncertainty are attributed to the limitations of our instruments. Others are a more austere restriction about what parts of a system we can plausibly access (e.g., a classical reading of the uncertainty principle as a statement about what we can \textit{measure}, not necessarily what \textit{is}). Both sources classify uncertainty as ignorance. One may believe there is no such thing as a view from nowhere, but in such models this is an epistemic restriction as opposed to an ontic conclusion. 

Classically, a sharp measurement corresponds to a partition of a sample space into disjoint subsets. Similarly, in quantum theory, a PVM is a partition of a vector space into disjoint subspaces. In contrast, a POVM forms a partition of a vector space in the sense that $\sum_i E_i =I$, but the POVM elements need not be projectors onto subspaces and may overlap. This is analogous to an unsharp classical measurement, where the outcomes cannot be identified with subsets of a sample space \emph{unless one performs the equivalent of a Naimark dilation}. For example, consider a sample space $\Omega = \{1,2,3\}$ for a three sided die. We can consider the most fined grained measurement, which distinguishes the individual events in the sample space. Alternatively, we can consider e.g., an odd/even measurement, corresponding to the partition $\{\{1,3\}, \{2\}\}$. Both are examples of \emph{sharp measurements}. Both can be represented by $0/1$-valued conditional probability matrices, e.g.,
\begin{align}
\begin{pmatrix} P(O) \\ P(E) \end{pmatrix} =\begin{pmatrix} 1 & 0 & 1 \\ 0 & 1 & 0 \end{pmatrix} \begin{pmatrix}P(1) \\ P(2) \\ P(3)\end{pmatrix}.
\end{align}
The top row $(1 \quad 0 \quad 1)$ gives the conditional probabilities $P(O|i) = \delta_{i \in O}$, which pick out precisely the atomic events in the subset corresponding to $O$---the same reasoning holds for the bottom row: $P(E|i) = \delta_{i \in E}$. This sort of calculation amounts to an application of the law of total probability, i.e., $ P(O)=\sum_i P(O|i)P(i)$. Now suppose we consider an \emph{unsharp measurement} of odd/even, which gives the correct reading $2/3$ of the time and an incorrect reading $1/3$ of the time. We can represent this equally well by a column stochastic matrix,
\begin{align}
\label{classical-unsharp}
\begin{pmatrix} P(O) \\ P(E) \end{pmatrix} =\begin{pmatrix} 2/3 & 1/3 & 2/3 \\ 1/3 & 2/3 & 1/3 \end{pmatrix} \begin{pmatrix}P(1) \\ P(2) \\ P(3)\end{pmatrix}.
\end{align}
But now our interpretation of a measurement as corresponding to a partition of the original sample space no longer works: fuzzy outcomes cannot be regarded as subsets. Of course, there is no mathematical difficulty: we can take any conditional probability matrix to represent a measurement. But if we continue to insist on the interpretation of measurements as partitions, we must \emph{dilate} the sample space and construct a sharp measurement which gives the same probabilities.

For example, we can take the dilated sample space to be $\Omega^\prime = \{(1, O), (2, O), (3, O), (1, E), (2, E), (3,E)\}$: the atomic events now specify the number of pips on the die \emph{and} the result of an odd/even measurement. Then the odd/even measurement can be modeled by the partition $\{ \{(1,O), (2,O), (3,O)\}, \{(1, E), (2, E), (3,E)\}\}$, and
\begin{align}
\label{classical-dilation}
\begin{pmatrix} P(O) \\ P(E) \end{pmatrix} =\begin{pmatrix} 1 & 1 & 1& 0 & 0 & 0 \\ 0 & 0 & 0 & 1 & 1 & 1\end{pmatrix} \begin{pmatrix}P(1, O) \\ P(2, O) \\ P(3, O) \\ P(1, E) \\ P(2, E) \\ P(3, E) \end{pmatrix}.
\end{align}
This reproduces the original statistics if we take $P(i, O) = P(O|i)P(i)$, where $P(i)$ are the probabilities we originally assigned to the number of pips, and $P(O|i)$ are the conditional probabilities we originally assigned to the odd outcome (and the same for the even outcomes). Clearly, any unsharp measurement can be dilated to a sharp measurement on an enlarged sample space in this way. For concreteness, suppose that we place a three-sided die in a box with a digital readout of odd or even. However, the box is defective: sometimes, even though the die shows 1, the box reports even. We have a choice about how to model this situation: we may treat the joint events, such as ``1 and odd,'' as atomic events (Eq. (\ref{classical-dilation})), or we may retain the die landing on 1, 2, or 3 as the atomic events and represent the box's false readouts through conditional probabilities (Eq. (\ref{classical-unsharp})). 

We can make the dilation explicit in Eq. (\ref{classical-dilation}) by writing
\begin{align}
\begin{pmatrix} P(O) \\ P(E) \end{pmatrix} =\begin{pmatrix} 1 & 1 & 1& 0 & 0 & 0 \\ 0 & 0 & 0 & 1 & 1 & 1\end{pmatrix} \begin{pmatrix}P(O|1) & 0 & 0 \\ 0 & P(O|2) & 0 \\ 0 & 0 & P(O|3) \\ P(E|1) & 0 & 0 \\ 0 & P(E|2) & 0 \\ 0 & 0 & P(E|3)\end{pmatrix} \begin{pmatrix} P(1) \\ P(2) \\ P(3) \end{pmatrix},
\end{align}
where the middle matrix of conditional probabilities is an ``isometry'' analogous to $V$ in Eq. (\ref{naimark}). Indeed, this has \emph{exactly} the same structure of a Naimark dilation in quantum mechanics. Moreover, suppose the odd/even digital box (the ``apparatus") begins in a ``ready state'' where it says ``odd'' with certainty. We can augment the isometry to a stochastic matrix which acts on the state of system and apparatus,
\begin{align}
\begin{pmatrix} P(O) \\ P(E) \end{pmatrix} =\begin{pmatrix} 1 & 1 & 1& 0 & 0 & 0 \\ 0 & 0 & 0 & 1 & 1 & 1\end{pmatrix} \begin{pmatrix}P(O|1) & 0 & 0 & 1 & 1 & 1\\ 0 & P(O|2) & 0 & 0 & 0 & 0\\ 0 & 0 & P(O|3) & 0 & 0 & 0 \\ P(E|1) & 0 & 0 & 0 & 0 & 0\\ 0 & P(E|2) & 0 & 0 & 0  & 0\\ 0 & 0 & P(E|3) & 0 & 0 & 0\end{pmatrix} \begin{pmatrix} P(1) \\ P(2) \\ P(3) \\ 0 \\ 0 \\ 0 \\\end{pmatrix},
\end{align}
where we have chosen the extra columns arbitrarily: the only restriction is that the columns sum to 1.\footnote{In fact, one may construct Naimark unitaries essentially the same way: for instance, one can stack the desired Kraus operators atop each other in a block-column matrix $V$, and then supplement it with extra mutually orthogonal columns to obtain a unitary.} We now have a ``measurement model'': the apparatus starts in the ``odd'' state, the system is coupled to the apparatus, and then a sharp measurement is made on both. 

Notice, however, that there is something somewhat arbitrary in our reasoning about dilations. For example, we could just as well have dilated a sharp measurement of odd/even, taking into account the odd/even outcomes in the sample space from the beginning. Why didn't we? Why were we content to take the smaller sample space as given, and view odd and even as emergent properties? Certainly, it is more economical. But if economy is the goal, we have a problem. If we consider all possible unsharp measurements, corresponding to all possible stochastic matrices, then to be principled, we ought to add \emph{all} their possible outcomes to the underlying sample space. This suggests that the representation in terms of stochastic matrices themselves is surely the most economical: from this point of view, sharp measurements are just the special case of $0/1$-valued stochastic matrices, and the ability to dilate an unsharp measurement into a sharp measurement is just potentially convenient mathematical trick useful when one wants to build a measurement model.

But there is a better argument. Really, we were content with the subset picture because a sharp odd/even measurement reduces to \emph{logical operations}, as it were, on the original sample space. Being odd or even means just that that the number of pips lies in the corresponding subset. In contrast, a noisy reading of odd or even is \emph{adding} something to the system. Somehow the apparatus for measuring odd or even is noisy, and this must be taken into account separately, whereas the original sample space represents the possible properties of the system itself. From this perspective, it therefore makes sense to enlarge the sample space because the noise is \textit{external} to the system. Unsharp measurements are not entirely grounded in possible properties of the system itself: the enlarged sample space takes this into account, and a consequence is that we can view the whole unsharp measurement as a sharp measurement of system and apparatus. 

Indeed, classically, it is always possible to take this view, that the system and the apparatus are able to be cleanly separated, the former contributing the meaning of the measurement and the latter introducing the noise. But as we have seen, \emph{not every unsharp quantum measurement can be viewed as a noisy sharp measurement}! There is no way to view, e.g., a coherent state measurement as just a noisy readout of a sharp measurement of position or momentum. In other words, even in principle we cannot clearly separate out what is intrinsic to the system and what is added by the apparatus in quantum mechanics (an observation made repeatedly by Bohr!) \cite{Bohr1937}. But this precisely removes the very motivation for considering sharp measurements as fundamental on the basis that they alone are grounded in the nature of the system itself!

\section{On the failure of classical intuitions}

Despite the arguments of the previous section, one may nevertheless maintain that in the classical case, a measurement by definition \emph{must} correspond to a partition of a sample space into disjoint subsets: anything else is simply convenience. After all, exactly one event in the sample space is taken to occur, and this event determines the outcome of all other measurements: to the extent that that atomic event is in a subset corresponding to an outcome, that outcome itself occurs. Introducing unsharp measurements without dilating the sample space is just a convenient shorthand. Similarly, in the quantum case, one may maintain that a measurement \emph{must} correspond to a partition of the identity into a disjoint subspaces: in analogy with the classical picture, if the state is supported entirely on a particular subspace, the corresponding outcome will occur with certainty. POVMs, with their nonorthogonal effects, are in clear tension with this intuition about what measurement is supposed to mean---but as we have seen, Naimark dilations relieve that tension by reworking a POVM into a PVM on a larger Hilbert space.

But is this the only way to relieve the tension? For at the end of the day, this is quantum mechanics: there must remain something irreducibly nonclassical somewhere, the choice being where to put it. After all, subspaces of a Hilbert space are simply not subsets of a sample space, even if there are some analogies. By the same token, a choice about where to put the ``quantum'' is also a choice about where to put the ``classical.'' For example, a completely different way of resolving the tension to generalize the notion of a sample space itself. A \emph{test space} consists of a set of outcomes and a set of overlapping subsets of these outcomes which correspond to measurements, or \emph{tests}: these were first proposed by Randall and Foulis \cite{FoulisRandall1972, RandallFoulis1973, Wilce2000TestSpaces}. For example, $\{\{{a,b}\}, \{b,c\}, \{a,c\}\}$ is a test space consisting of three measurements, each with two outcomes, but where each outcome appears in two different measurements. A simple example: Foulis's famous butterfly box $\{\{a,b,c\}, \{c, d, e\}\}$, consisting of two measurements, with the outcome $c$ in common.\footnote{A firefly is inside a box with two windows: looking through the front window tells one whether the firefly is in the left part of the box, the right part of the box, or not glowing; looking through the side window, tells you whether its in the front part or the back part, or not glowing. The shared outcome is: not glowing. Note that this can be given a classical hidden variable model.} A \emph{state} on a test space is an assignment of probabilities to outcomes such that on each test, or measurement, the probabilities sum to 1. One can confirm that in the first example, the only possible state assigns $1/2$ to each test, whereas in the second case, one obtains a more interesting convex set of possible distributions. Test spaces are a complementary formulation of generalized probabilistic theories \cite{harding2026orderunitspacesprobabilistic}. 

Importantly, each test can be viewed as a classical sample space: the generalization is that the sample spaces corresponding to irreducibly different measurements are separate sets, although they may overlap. (We note that this is different from the idea that outcomes within a single measurement can ``overlap'' in a Hilbert space sense.) Here the distinction between projective measurements and POVMs emerges from the overlapping structure of the tests, or equivalently, from the possible state assignments. In other words, rather than trying to fit all measurements into a single sample space as partitions, we allow for distinct measurements to have their own sample spaces, which need not be disjoint. There is not one single atomic set of events to which every measurement can be resolved. In this sense, the very distinction between PVMs and POVMs is already elided. If tension arises because of the classical intuition that measurement outcomes ought not to ``overlap,'' then passing to test spaces is as reasonable way of relieving the tension as asserting that all POVMs are realized by Naimark dilation. The point is that classical intuition must fail somewhere---although, it must be said, reading ontological significance into one particular type failure is dangerous as every failure is relative to one particular way of cashing out classicality \cite{elia2026}.

For example, let us examine another way of cashing out the concept of classicality. From a very successful point of view, classical physics is founded on the notion of a phase space. For example, a single particle can be characterized by a single point $(x,p)$ on the \emph{phase plane}, whose two axes correspond position and momentum respectively. Under a harmonic oscillator potential, the phase point of the particle for example traces out a perfect circle. Crucially, the phase point is an atomic event in the classical sample space, and each is perfectly distinguishable from every other. Since position and momentum are not perfectly jointly measurable in quantum theory, this classical notion will have to fall apart. As is well known, the idea of discretizing phase space played a crucial role in the development of quantum mechanics, for example, in the Bohr-Sommerfeld quantization scheme \cite{Bohr1913, Sommerfeld1916}. To this day, the idea that quantum mechanics is the process of beginning with a classical phase space and following some kind of quantization procedure is very common, and there are many highly sophisticated techniques for doing so (e.g., \cite{Gazeau2009CoherentStates}). 

Given our comments earlier on coherent states, it is not hard to see that POVMs provide the most natural way of cashing out the idea of ``phase space'' quantum mechanically. One may begin with a classical phase space which possesses some symmetry (e.g., the symmetry of the plane). Quantization is achieved by introducing a set of ``coherent states'' on a Hilbert space which saturate the relevant uncertainty principles, and which are covariant under the symmetry group. These coherent states generically form an informationally complete POVM, giving the scheme an operational interpretation. Once ``coherent state quantization'' is achieved, then the usual formalism can be recovered. It is notable that the introduction of the coherent state POVM actually comes first in the mathematical story, and their ``overlapping outcomes'' are necessary to maintain the connection to a classical phase space at all.

For example, one can consider the canonical coherent state measurement, that is, one whose coherent states are as localized as possible in the phase plane while being compatible with the Heisenberg uncertainty principle. Their position and momentum distributions are Gaussians centered at some $(x,p)$ point---nevertheless, the measurement \emph{cannot} be viewed as a simultaneous sharp measurement of position and momentum with added noise, as one would expect classically. An early model of such a ``compromising'' joint measurement of conjugate observables was given by Arthurs and Kelly \cite{Arthurs1965}\footnote{In fact, these coherent states were already introduced by Schr\"odinger \cite{schrodinger1926}, and their modern role in quantum optics was developed, among others, by Glauber and Sudarshan \cite{glauber1963,sudarshan1963}. For an example of how to realize them on an optical mode using beamsplitters, see \cite{Paris2012, KiukasLahti2008}.}. Identifying the phase plane with the complex plane, so that coherent states can be labeled with a complex number, the squared overlap between two coherent states is $|\langle \alpha|\beta\rangle|^2 = \exp(-|\alpha-\beta|^2)$.  From the perspective of a coherent state POVM, a phase-space point is merely a label for a measurement outcome, which may be associated with a projection onto the corresponding coherent state. Because distinct coherent states have nonzero overlap with each other, we say that they are not all perfectly distinguishable from each other. A coherent state probability distribution is sometimes called a \emph{Husimi distribution} \cite{Husimi1940}, and the canonical coherent state measurement gives just one example: as we have noted, the notion of coherent states can be generalized to other phases spaces. For example, one can introduce spin-coherent states for spin-$j$ systems, which have all their angular momentum concentrated along a single axis, and which transform into each other under three dimensional rotations \cite{Radcliffe1971SpinCoherent}. A systematic framework for realizing coherent state measurements by continuously monitoring the self-adjoint observables corresponding to Lie algebra generators has been worked out by Jackson and Caves \cite{Jackson2023}. Moreover, the theory of coherent states is intimately tied to the notion of a Wigner distributions, a joint quasiprobability distribution over incompatible observables \cite{CahillGlauber1969Quasiprobability}. 

In a sense, a coherent state is a semiclassical state, as localized in a given phase space as possible while respecting quantum theory. But one can reverse the intuition and put quantum mechanics first: the very idea of the phase space arises from the existence of such POVMs. Indeed, they correspond to a particular mode of interaction with the system. For instance, suppose one models a system with a finite dimensional Hilbert space. One could represent the state in terms of a probability distribution on the spin coherent measurement, that is, a probability distribution over the sphere. Such a picture of the quantum state emphasizes the degree to which the state has spherical symmetry: to the extent that one can rotate the spin, the probability distribution on the sphere rotates accordingly. Yet one can pick a quite different coherent state measurement on the same system: for example, a torus coherent state measurement. Here both position and momentum are understood to wrap around a circle. The relevant symmetries are not spherical rotations, but rather separate rotations along the two circles of the torus. The torus coherent states are as localized as possible in position and momentum so defined, and transform nicely under the torus's symmetries \cite{murenzi2024weylheisenbergcovariantquantizationdiscrete, joseph2025generalizedgottesmankitaevpreskillstatesquantum, Kowalski2007, Tubani2010}. Thus for the same system, two distinct coherent state measurements allow us to understand the system in terms of two different phase spaces, with two different notions of coherent states representing semiclassical, phase-space localization. The point is that there is no ``true'' underlying phase space: there are just different ways of \textit{relating} to the same system. In short, the idea of phase space itself originates from a particular kind of POVM. If one takes phase space to be the sacred principle of classicality, the overlapping effects of a POVM are the cost of doing business. 

\section{Conclusion}

In this article, we have endeavored to introduce both physicists outside of the quantum information community and philosophers of science to generalized quantum measurements, and the philosophical issues they raise. It is common to encounter an austere axiomatization of quantum theory consisting only of unitary evolution and projective measurements. More modern treatments instead foreground quantum channels and POVMs. There is a prevailing folklore, however, that these latter constructions are always ``really just'' unitary evolution (and projective measurements) on a larger Hilbert space. This belief allows one to hold onto the worldview associated with unitary evolution and projections, despite POVMs being the more general class of measurements. 

We have given a broad overview to the quantum measurement formalism and delved a bit into its history. Within the community, two warring camps, the Churches of the Larger and Smaller Hilbert Space, have coalesced around this issue of ``purification dogma.'' The objects favored by the former are state vectors and PVMs, the latter density matrices and POVMs. They are really two distinct schools of thought about quantum mechanics. We admit to our sympathies for the Church of Smaller Hilbert Space, and offer a slew of arguments against PVM-fundamentalism, taking aim at several notions which have wide currency in the community. We hope to have busted the following myths: 1) the idea that Naimark extensions are strictly necessary to realize POVMs, 2) that POVMs are just fuzzy PVMs, 3) that Naimark extensions require considering truly ancillary systems (external ancillas), 4) that Naimark extensions are compatible with families of POVMs, 5) that measurement models are a necessary starting place for doing physics, and 6) that the motivations and problems with Naimark's extension have something unique to do with quantum mechanics. We then showed that if phase-space representation is the goal, then POVMs, not PVMs, are a better fit for classical intuition (meaning there is more than one way to satiate the classical worldview). We hope this chapter invites its readers to consider the degree to which problems in quantum interpretation are conceptual snags related to what is regarded as the core formalism of the theory: changing the formalism, allows one to redirect one's attention to mysteries that may lie elsewhere.

\section{Acknowledgements}

This work was supported by Grant 62424
from the John Templeton Foundation. The opinions expressed in this publication are those of the author and do not necessarily reflect the views of the John Templeton
Foundation.

\bibliographystyle{unsrturl}
\bibliography{povms.bib}
\end{document}